# Nanoscale imaging of the domain wall strain tensor in a uniaxial ferroelectric

Edoardo M. Zatterin[1], Stéphane Labat[2], Dong Jik Kim[3], Catherine Dubourdieu[3,4], Olivier Thomas[2], Tobias U. Schülli[1], Thomas W. Cornelius[2,*]

*[1]ESRF - The European Synchrotron, 71 Avenue des Martyrs, Grenoble 38000, France*

*[2]Aix Marseille Univ, Univ Toulon, CNRS, IM2NP UMR 7334, Marseille, France*

*[3]Institute Functional Oxides for Energy-Efficient Information Technology, Helmholtz-Zentrum Berlin für Materialien und Energie GmbH, Hahn-Meitner-Platz 1, 14109 Berlin, Germany*

*[4]Freie Universität Berlin, Physical and Theoretical Chemistry, Arnimallee 22, 14195 Berlin, Germany*

*Email: thomas.cornelius@im2np.fr

***Corresponding author:**

Thomas W. Cornelius

IM2NP UMR 7334 CNRS

Aix-Marseille Université

Faculté des Sciences, Campus de St Jérôme - Case 262

Avenue Escadrille Normandie Niemen

13397 Marseille Cedex 20

France

Email: thomas.cornelius@im2np.fr

# Abstract

$LiNbO_3$ is a uniaxial ferroelectric of technological importance, particularly in photonics. Domains and domain walls play a key role in its functionality. The strain field in ferroelectric domains and in the vicinity of ferroelectric domain walls in a periodically poled congruent $LiNbO_3$ crystal was imaged by high-resolution scanning X-ray diffraction microscopy measuring three non-collinear Bragg reflections. The obtained spatially resolved strain tensor components and rotation tensor components visualize the deformation of the lattice of few $10^{-5}$ and few $10^{-5}$ radians, respectively, in a range of about 250 nm in the vicinity of the domain walls. The inhomogeneous strain fields likely originate from the accumulation of defects and defect clusters and the internal domain wall structure, which induce local charging and thus an internal electric field of the order of 3.3 kV/mm.

Ferroelectric domain walls (DWs) have recently been shown to possess unexpected functionalities, suggesting their potential as active elements in novel nanoelectronic devices [1, 2]. The discovery of electrical conductivity at ferroelectric DWs [3] sparked much research, as their controlled nucleation, movement, and annihilation would allow the deterministic re-configuration of conducting pathways within a device – a promising feature for the development of a new generation of nanoelectronic and/or neuromorphic devices [4, 5]. Many ongoing research efforts into conducting DWs have focused on $LiNbO_3$ (LNO), a uniaxial ferroelectric used extensively in non-linear optic and electro-optic devices. Here, DW conductivity is predicted [6] and observed [7, 8] to result from inclined DWs with partial head-to-head or tail-to-tail polarisation components, leading to an accumulation of free carriers. A single DW could be reversibly switched between multiple resistive and conductive states by changing the near-surface inclination angle through the application of local sub-coercive electrical biases [9], enabling the development of DW memristive devices [10] and DW diodes [11, 12]. Different resistive states can also be accessed by applying uniaxial stress, accumulating screening charges on the DW *via* the piezoelectric effect [13].

Despite all the research and functionalities mentioned above, little is still known about the internal DW structure, which is supposed to be strain-free. However, this often does not seem to be the case [14]. Commercial LNO crystals are typically congruent, *i.e.* Li deficient and thus defective, which may induce complex strain fields. Overall, the peculiarities of DWs in $LiNbO_3$ are considered representative for local DW structure and defect-DW interaction in all ferroelectric materials [1, 15]. Here, we employ scanning X-ray diffraction microscopy (SXDM), with 65 nm resolution, to image the full lattice strain and rotation tensors of a written domain and its DWs in congruent $LiNbO_3$. This allows to quantify the complex strain state at DWs in a prototypical uniaxial ferroelectric, providing important input for the rapidly evolving field of DW nanoelectronics.

A commercial z-cut periodically-poled congruent $LiNbO_3$ single-crystal with dimensions of 3 x 3 x 0.5 $mm^3$ and domain pitch and size both equal to 5 µm was obtained from Asylum Research. The SXDM experiment was carried out on beamline ID01 at ESRF [16]. An incident X-ray energy of 9 keV was selected using a Si(111) double crystal monochromator with resolution $\Delta\lambda/\lambda = 10^{-4}$. A Fresnel zone plate (FZP) with 300 µm diameter and 60 nm outer zone width was employed to focus the incident ~$10^{10}$ photons/sec into a spot of 51 x 58 $nm^2$ full-width at half-maximum, as measured *via* ptychography of a Siemens star serving as reference object (see Fig. S1 in the Supporting Information) [17, 18]. The X-ray intensity in the focal spot was therefore equal to ~$10^{-5}$ W. Nanodiffraction patterns were collected using a Maxipix 2D Si photon-counting detector [19] with 55 µm pixels placed 1.2 m downstream of the sample stage. Data analysis was carried out using the Python packages id01-sxdm [20], XSOCS [21], and xrayutilities [22].

The $LiNbO_3$ sample was positioned on the ID01 goniometer so that the *c* axis of the crystal and the periodic domain walls were parallel to the *z* and *y* axes of the laboratory coordinate frame, respectively, as sketched in Fig. 1(a), and placed at the (0 0 12) specular diffraction condition ($\theta = 36.7$ ° resulting in a beam footprint of about 90 nm). The Cartesian axes (*x, y, z*) used throughout this work for the strain and rotation tensor components, as well as for the orthonormal reciprocal-space coordinates ($Q_x$, $Q_y$, $Q_z$), coincide with this laboratory frame: *z* is parallel to the crystallographic *c* axis, *i.e.* to [001]; *y* runs parallel to the domain walls along [210], a direction parallel to the reciprocal-lattice vector $a^*$; and *x* is perpendicular to the domain walls, along [010]. Readout of the 2D detector yields a nanodiffraction pattern $I(D_x, D_z)$, where *I* is the scattered intensity and $D_x$, $D_z$ are the detector's axes. This pattern corresponds to a 2D slice through the 3D reciprocal space volume occupied by the selected Bragg peak (here (0 0 12)), drawn as a red plane in Fig. 1(a).

SXDM maps were obtained by raster scanning the sample along the *x* and *y* axes relative to the focused beam using a commercial piezoelectric stage installed on the diffractometer; at each (*x, y*) position of the raster, the detector was exposed for a few milliseconds and a $I(D_x, D_z)$ nanodiffraction pattern was recorded. The detector exposure was synchronised with a continuous motion of the piezoelectric sample stage, so that data collection occured with practically no overhead [23]. This procedure results in the 4D dataset $I(x, y, D_x, D_z)$ and is thus termed 4D-SXDM.

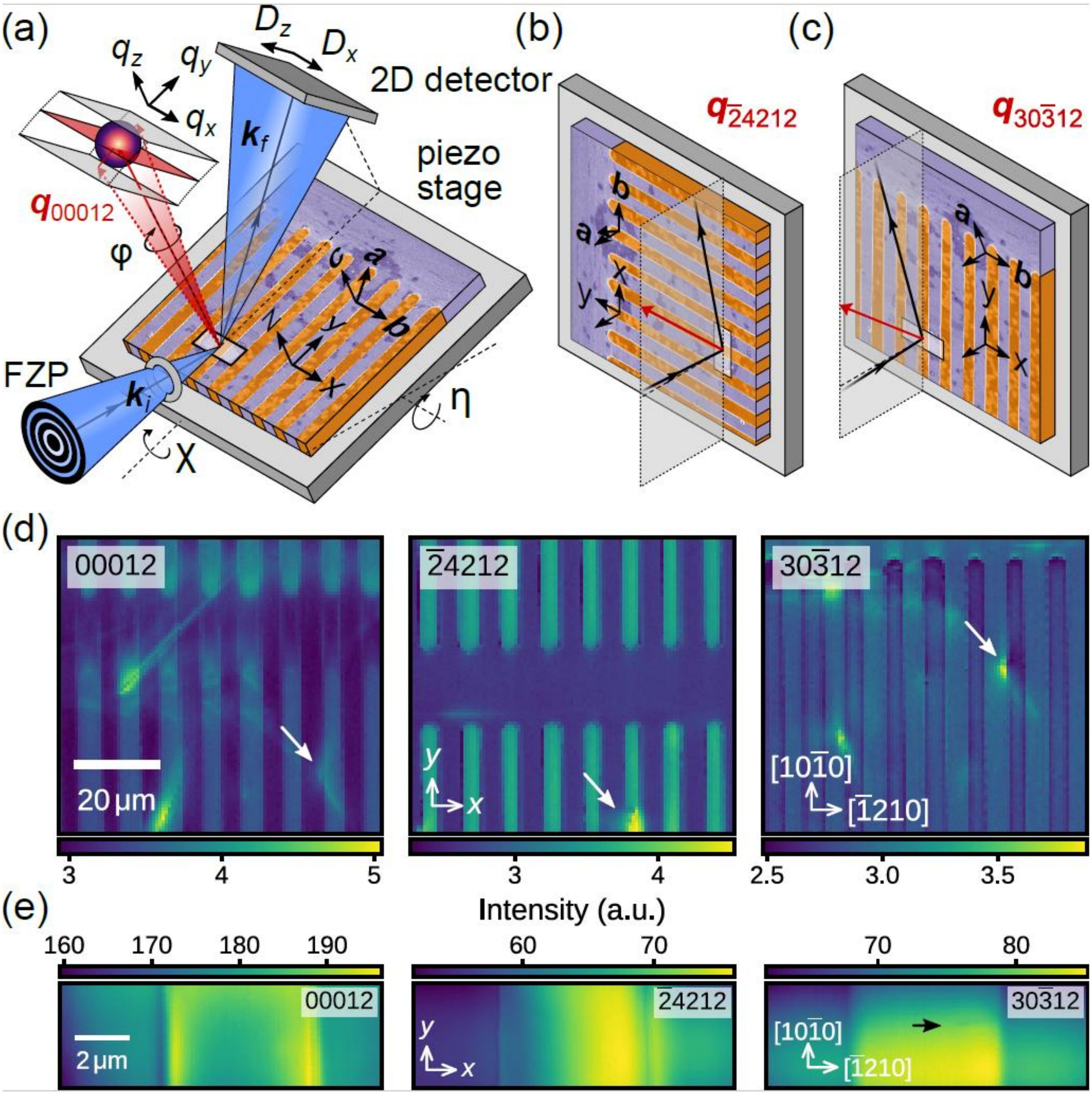

**Fig. 1 : Description of the SXDM experiment. The incident X-ray beam $k_i$ is focused by a Fresnel zone plate (FZP) while the sample is rotated so that the q vector points to the (a) (0 0 12), (b) (-2 4 12), or (c) (3 0 12) Bragg peak. The diffraction pattern obtained on a 2D detector in such condition corresponds to a 2D slice through the 3D Bragg peak (sketched in red in (a)) originating from a tiny illuminated volume only. The sample is raster scanned (80 x 80 $\mu m^2$ area using a 700 nm step size) while the detector is continuously exposed, resulting in a 4D scattered intensity dataset $I(x, y, D_x, D_z)$. (d) Integration of each 4D-SXDM dataset along the detector dimensions ($D_x$, $D_z$) yields the intensity map of the corresponding peak, projected along the incident beam propagation direction. (e) Spatial distribution of the intensity of the indicated peak in the same target area (4 µm x 12 µm area using a 70 nm step size) covering a central switched domain in the pristine matrix, obtained by integration of the corresponding 5D-SXDM $I(x, y, Q_x, Q_y, Q_z)$ datasets along the three q-space dimensions. A 5D-SXDM dataset is obtained by collecting multiple 4D-SXDM maps at different incident angles, spanning a range of q vectors and thus covering a 3D volume in reciprocal space as sketched in (a). The black arrow in the (3 0 12) map identifies a region of inadvertent X-ray beam damage.**

To obtain a first overview of the sample, a large, low-resolution 4D-SXDM map was measured over an 80 x 80 $\mu m^2$ area using a 700 nm step size and 0.01 s exposure time. Integration of the output 4D dataset along ($D_x$, $D_z$) gives the spatial distribution of the (0 0 12) diffracted intensity, shown in the leftmost panel of Fig. 1(d). A periodic 180° ferroelectric domain pattern with sizes consistent with the sample's specifications is readily visible. Thanks to the difference of about 9 % at 9 keV in the (0 0 12) structure factor [24] between unit cells whose spontaneous polarisation points in opposite directions and a small lattice distortion of the written domains relative to the pristine matrix (as will be discussed below), which displaces the (0 0 12) peak relative to the red plane in Fig. 1(a), the intensity captured by the detector varies from the written domains to the surrounding matrix. The same large 4D-SXDM maps were repeated at the ($\bar{2}$ 4 12) (Fig. 1(b)) and (3 0 12) (Fig. 1(c)) Bragg conditions. The corresponding spatial distributions of diffracted intensity are displayed in Fig. 1(d). The result of integrating the 4D-SXDM datasets along ($x$, $y$), yielding the average diffraction patterns over the probed area, is shown in Fig. S2 in the Supporting Information, where the horizontal streak originates from the DWs.

SXDM data stem from diffraction integrated along the propagation path of the incident beam. In this case, the beam penetrates the 0.5 mm thick $LiNbO_3$ crystal by ~35 μm x sin $\eta$ before being attenuated to 1/e of its intensity [25], where $\eta$ is the beam incidence angle (Fig. 1(a)). Domains in the (0 0 12) map appear smeared out in the $y$ direction since $\eta$ for this reflection is comparatively low (36.7 °). The effect is instead absent for the ($\bar{2}$ 4 12) and (3 0 12) maps, as in both cases $\eta$ ~ 90 °. It has to be noted that this projection effect is absent in the direction perpendicular to the DWs for all three probed Bragg reflections, which is crucial for the outcome of this study.

The relative shift of the probed area between the SXDM maps taken at the three reflections is due to the limited stiffness of the ID01 sample stage over large angular movements. This shift was estimated based on the location of a defect marked in Fig. 1(d) with a white arrow, which allows to identify the same (randomly selected) written domain in all three 4D-SXDM maps. Around its location, high-resolution 4 x 12 $\mu m^2$ maps using 70 nm step size and 0.03 s exposure time were recorded for each targeted Bragg peak. These maps were repeatedly obtained at 45 different incident beam angles over a +/- 0.15 ° interval centred on each peak intensity maximum, thus giving rise to three 5D datasets of the kind $I(x, y, D_x, D_z, \eta)$ – a type of measurement termed 5D-SXDM. Changing the incidence angle as part of a 5D-SXDM measurement is equivalent to moving the resolution plane in reciprocal space relative to the Bragg peak as sketched in Fig. 1(a).

Considering the orientation of the $LiNbO_3$ crystallographic axes relative to the diffractometer coordinate frame allows to linearly interpolate the 5D datasets to orthonormal reciprocal space, obtaining $I(x, y, Q_x, Q_y, Q_z)$ (Fig. 1(a) [22]. Note how such a dataset is effectively analogous to a 2D grid of local 3D reciprocal space maps (3D-RSMs). Integrating the datasets along $(Q_x, Q_y, Q_z)$ gives the spatial distribution of the intensity of each probed reflection covering the target domain, shown in Fig. 1(e). Inspection of Fig. 1(e) immediately permits to distinguish the central written domain and its DWs from the surrounding matrix. Intensity variations in the maps are primarily caused by local lattice distortions, which shift the Bragg peak in reciprocal space relative to the reciprocal volume covered by the 5D-SXDM scan thereby altering the total 3D diffracted intensity measured as a function of $(x, y)$. Note that unlike in the 4D-SDMX case (Fig. 1(d)), these 5D-SXDM maps capture the intensity of the full 3D peak volume as opposed a 2D slice through it. The average 3D-RSMs, computed by integrating the same datasets over $(x, y)$ are shown in Fig. S3 of the Supporting Information.

The 5D-SXDM datasets were further processed by computing the projections of each local 3D-RSM composing the $(x, y)$ grid along the three orthogonal $(Q_x, Q_y, Q_z)$ dimensions and fitting the resulting 1D profiles with a Gaussian, extracting its centre. The results are the 2D vector fields $Q_{0\ 0\ 12}$, $Q_{3\ 0\ 12}$ and $Q_{\bar{2}\ 4\ 12}$, *i.e.* 2D arrays of vectors each pointing to the corresponding hkl reciprocal lattice node whose exact position is defined by the local crystal structure at $(x, y)$. The three vector fields are combined to obtain the $LiNbO_3$ reciprocal lattice basis:

$$\vec{c}^* = \frac{1}{12}\vec{Q}_{0\ 0\ 12} \tag{1}$$

$$\vec{b}^* = \frac{1}{4}\left(\vec{Q}_{\bar{2}\ 4\ 12} - \vec{Q}_{0\ 0\ 12} + 2\vec{a}^*\right) \tag{2}$$

$$\vec{a}^* = \frac{1}{3}\left(\vec{Q}_{3\ 0\ 12} - \vec{Q}_{0\ 0\ 12}\right) \tag{3}$$

from which the direct space basis $\mathbf{A}(x, y) = \boldsymbol{abc}$ [26] is derived. In computing the bases, a precise relative alignment of the $\boldsymbol{Q}$ vector fields over the $(x, y)$ grid was achieved to spatially match the datasets thanks to the diffuse scattering signal originating from the domain walls, which encodes their location independent of the probed peak (see Fig. S4 in the Supporting Information).

A reference basis $A_0 = \boldsymbol{a}_0\boldsymbol{b}_0\boldsymbol{c}_0$ is then defined from a set of lattice parameters representing the undeformed structure. The latter is assumed to be the average of matrix $\mathbf{A}$ over the $(x, y)$ coordinates that correspond to the $LiNbO_3$ matrix, *i.e.* the region of the 5D-SXDM maps left and right of the target central domain visible in Fig. 1(e). The obtained parameters are $a_0 = b_0 = 5.15$ Å and $c_0 = 13.86$ Å in good accordance with the literature [27].

It should be noted that the absolute precision in determining matrices $\mathbf{A}$ and $\mathbf{A}_0$ is limited by the finite resolution of the 5D-SXDM scans in reciprocal space. The latter is determined by the divergence of the incident focused beam $\Delta\alpha_i = 0.13\ °$ and the acceptance of a single detector pixel $\Delta\alpha_f = 0.016\ °$, giving at best $\Delta Q_x = \Delta Q_y = 0.01\ Å^{-1}$ (at $\eta = 36.7\ °$), and $\Delta Q_z = 8.4 \times 10^{-3}\ Å^{-1}$ (at $\eta = 90\ °$) [28]. Moreover, the diffractometer sphere of confusion combined with the limited stiffness of the sample stage introduces an additional source of angular errors which, if unaccounted for, could for example place the (3 0 12) and (0 0 12) average peak positions at different $Q_z$ coordinates. This would not be consistent with the hexagonal reciprocal lattice of the $LiNbO_3$ crystal. To account for these angular errors, the 5D-SXDM datasets are corrected so as to ensure that on average, *i.e.* over the probed area, the hexagonal symmetry holds.

Assuming that the small crystal volumes probed at each $(x, y)$ position by the nano-focused beam are deformed elastically, so-called polar decomposition is used to extract the strain $\boldsymbol{\epsilon}(x, y)$ and the rotation $\boldsymbol{\omega}(x, y)$ tensors from the matrix $\mathbf{T}(x, y) = \mathbf{A}(x, y)\mathbf{A_0}^{-1}(x, y)$, which describes the linear transformation from the reference to the distorted crystal lattice [29, 30]. In general, T simultaneously deforms and rotates the crystal lattice. Polar decomposition separates these two effects by writing T as the product of two matrices: an orthogonal matrix, describing a rigid rotation of the probed crystal volume, and a symmetric matrix, describing how this volume is stretched or compressed along three mutually perpendicular directions. For an undeformed lattice the symmetric matrix would be the identity; its deviation from the identity therefore yields the strain tensor $\epsilon$. Likewise, the orthogonal matrix yields the rotation tensor $\omega$, whose components quantify small rigid rotations of the lattice around the laboratory axes. It is further assumed that no symmetry restrictions are imposed on $\mathbf{T}$, *i. e.* the deformed basis $\mathbf{A}$ is allowed to lose any hexagonal symmetry element characteristic of $\mathbf{A}_0$. Note that, compared to what is stated above, the precision in determining $\mathbf{T}$ and therefore $\boldsymbol{\epsilon}$ and $\boldsymbol{\omega}$ is only limited by the smallest *relative* movement of the Bragg peaks in reciprocal space that can be measured; this is of sub-pixel precision and equal to the propagation of the standard error on the Gaussian fit, of the order of $10^{-5}$ [31, 32, 33].

The six independent components of the lattice strain tensor $\boldsymbol{\epsilon}(x, y)$ measured over the target domain are shown in Fig. 2(a). The horizontal dashed lines overlaid on each subplot delimit the $y$ range within which the strain was averaged to extract strain profiles along $x$, which are presented in Fig. 2(b). The domain walls are readily identified in both figures as regions of rapidly changing contrast and are marked in Fig. 2(a) and (b) as vertical dashed lines and shaded areas, respectively. The same plot annotations are used in Fig. 3, which shows the three independent components of the lattice rotation tensor and its profiles.

We focus first on the region corresponding to the central target domain and the surrounding matrix, momentarily ignoring the domain walls. Inspection of Fig. 2 shows that, relative to the matrix, the domain is tensile strained out-of-plane by $\varepsilon_{zz} \sim 2 \times 10^{-5}$ as well as in-plane along $x$ by $\varepsilon_{xx} \sim 1 \times 10^{-5}$, while it is compressed along $y$ by $\varepsilon_{yy} \sim -2 \times 10^{-5}$. The shear strain $\varepsilon_{xz}$ changes from approximately $0.5 \times 10^{-5}$ to $-0.5 \times 10^{-5}$ when passing from the left-hand side to the right-hand side of the probed area. Such shear in the $xz$ plane is consistent with the lattice displacement caused by the expansion of the domain along $z$ while being constrained in $x$ by the surrounding matrix. Conversely, $\varepsilon_{yz}$ only fluctuates around 0 by $< 0.25 \times 10^{-5}$, as the compressive strain $\varepsilon_{yy}$ is not constrained by the matrix along $y$, since the domain spans hundreds of μm in that direction. Finally, the in-plane shear strain amounts to $\varepsilon_{xy} \sim -1 \times 10^{-5}$ for the whole domain, which is likely the result of the combination of uniaxial tension and compression along $x$ and $y$, respectively, with the mechanical constraint along $x$.

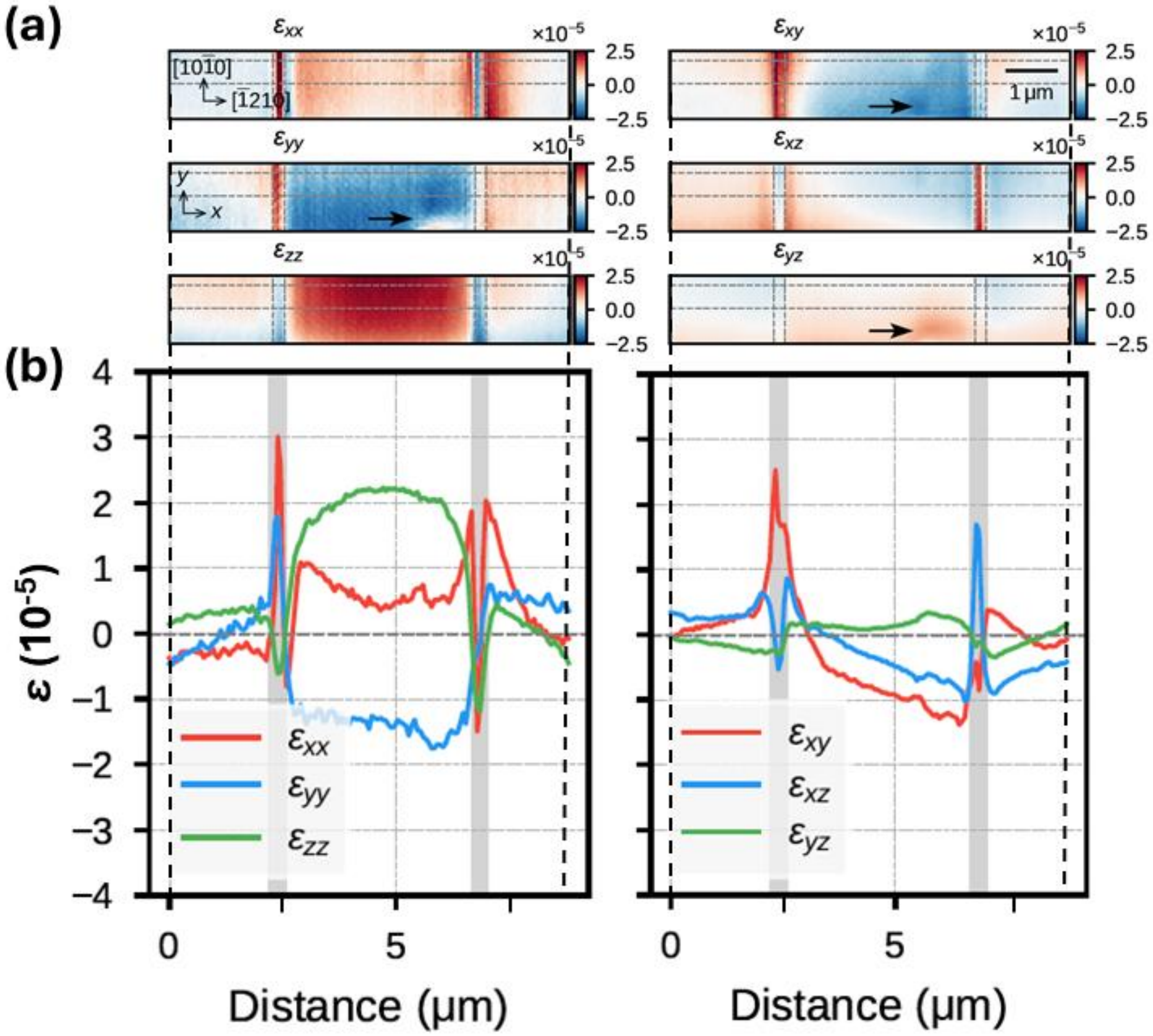

**Fig. 2 : Spatial distribution of the strain tensor components across a written domain in periodically-poled congruent $LiNbO_3$. (a) Map of the axial ($\epsilon_{xx}$, $\epsilon_{yy}$, $\epsilon_{zz}$ ) and shear ($\epsilon_{xy}$, $\epsilon_{xz}$, $\epsilon_{yz}$ ) strain components integrated along the crystal surface normal [001]. A “reversed” domain written in the as-grown matrix is visible in the centre of the map. (b) Profiles of the axial and shear strain components shown in (a) along the $x$ direction (*i.e.* along [010]) obtained averaging the corresponding strain map within the horizontal dotted lines in (a). Vertical dotted lines in (a) and shaded areas in (b) are drawn at equivalent positions and serve as a guide to the eye, indicating the location of ferroelectric domain walls.**

The situation depicted by Fig. 2 thus corresponds to the central domain that ``bulges out'' of the matrix towards $z$ and along $x$. Inspection of the map and of the line profile of $\omega_{zx}$ in Fig. 3(a) and (b), respectively, *i.e.* the rigid lattice rotation around the $y$ axis, corroborates this picture: a continuous rotation of the surface normal around $y$ from the left to the right of the probed area. On the other hand, the two other rotation tensor components for $\omega_{xy}$ and $\omega_{yz}$ are rather constant with values of about -0.8 x $10^{-5}$ and 0.4 x $10^{-5}$, respectively.

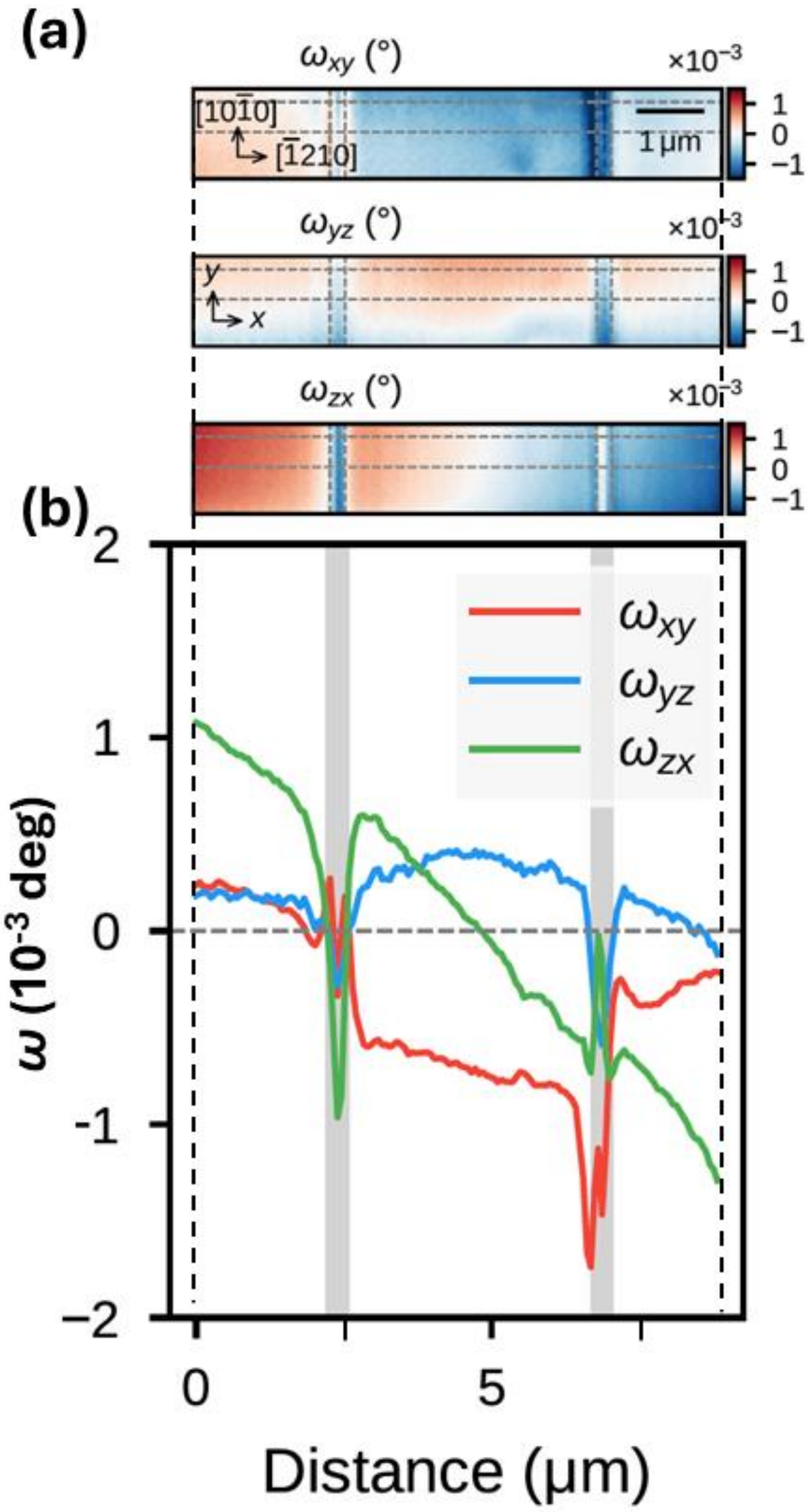

**Fig. 3 : Spatial distribution of the rotation tensor components in periodically-poled congruent $LiNbO_3$. (a) Map of the $\omega_{xy}$ (yaw, rotation around [001]), $\omega_{zx}$ (pitch, rotation around [210]), and $\omega_{yz}$ (roll, rotation around [010]). (b) Profiles of the rotation components shown in (a) along the *x* direction obtained by averaging the corresponding map within the horizontal dotted lines in (a).**

Commercial $LiNbO_3$ crystals such as the one used in this study are usually congruent: that is, grown with a composition that favours solidification from the melt without phase separation, giving high crystal quality. However, congruent $LiNbO_3$ is lithium deficient, with a concentration ratio $c_{Li}/(c_{Li} + c_{Nb})$

~ 0.485 [15]. This non-stoichiometry is realised *via* Li vacancies and Nb antisite lattice defects, which arrange in dipolar clusters of the form $Nb_{Li}^{4+} + 4V_{Li}^{-}$ [34]. The measurement of asymmetric polarisation loops in congruent $LiNbO_3$ [35] initially lead to the development of a microscopic model assuming defect dipoles only parallel to the spontaneous polarisation direction $P_s$ [36]. The volumetric space-charge resulting from the dipoles would give rise to an internal electric field $E_{int}$ confined along $z$, producing the polarisation loop asymmetry and further inducing a piezoelectric strain in congruent $LiNbO_3$ crystals. Measurements of uniaxial $\varepsilon_{zz}$ strain in written congruent $LiNbO_3$ domains by digital holography [37, 38] and X-ray topography [39, 40] gave $E_{int}$ of 1.2 to 2.5 kV/mm, in good accordance with $E_{int}$ values discerned from the polarisation loops [35], supporting the validity of the microscopic model.

However, recent theoretical calculations [34] and Raman spectroscopy experiments [41] suggest that the defect clusters can possess a plethora of configurations, giving rise to dipole moments not limited to the $z$-axis resulting in a complex non-uniaxial $E_{int}$. The complex strain state reported in Fig. 2 supports this revised scenario of a generally non-uniaxial $E_{int}$. At the same time, using the $\varepsilon_{zz}$ measured in this work and $d_{33}$ = 6 pm/V [42] results in $E_{int}$ = 3.3 kV/mm, in good accordance with literature values. Note that the domain actually exhibits a strong strain gradient along z at the free surface as demonstrated by finite element method simulations (see Supporting Information for more information). The large penetration depth of the 9 keV X-ray beam of 35 µm leads thus to an underestimation of the measured $\varepsilon_{zz}$ and, thus an underestimation of the internal electric field. The bump-like shape of the written domain is consistent with what was previously discerned by X-ray topography [39, 43]. The capability of SXDM to image the full strain tensor suggests a situation that is not adequately described by the original microscopic model.

We now turn our attention to the domain walls. The strained region in the vicinity of the DWs extends $\sim$ 250 nm, as marked by grey dashed lines in Fig. 2. This is 40 to 200 times smaller than values reported in the literature. Note that in the past, only the strain exerted by the written domain as constrained by the matrix was considered, not at the DW itself, since the resolution was not sufficient to resolve individual DWs. The strain at DWs is markedly different to the one experienced by the written domains, which has several reasons: (i) they have a different crystal structure than the polar matrix; (ii) they separate regions of opposite piezoelectric strain due to $E_{\text{int}}$; (iii) they may display kinks [44]; and (iv) defects accumulate there [45, 46], inducing strain *via* lattice distortions and locally enhancing $E_{\text{int}}$.

Two-dimensional maps of the out-of-plane strain $\varepsilon_{zz}$ computed from the (3 0 12) 4D-SXDM measurements taken before and after the 5D-SXDMs recordings are presented in Fig. 4(a) and (b), respectively. The spatial distribution of $\varepsilon_{zz}$ over a 100 x 100 $\mu m^2$ area containing the target domain is presented in Fig. 4(a). This was computed from a (3 0 12) 4D-SXDM measurement analogous to that reported in Fig. 1(d) and was taken before the three 5D-SXDM scans that resulted in Fig. 2 and Fig. 3. It should be noted that, unlike the case of Fig. 2, here the $\varepsilon_{zz}$ values can only be considered as qualitatively reliable, as they were extracted from a limited portion of reciprocal space (*i.e.* a 2D slice as opposed to a 3D volume). Additionally, the displacement of an off-specular Bragg peak along $Q_z$ in reciprocal space is also sensitive to shear strain components. Nevertheless, all of the written domains exhibit a tensile out-of-plane strain consistent with the above discussion.

The rectangular area where the 5D-SXDM scans were taken is marked by a black arrow in both figures. A region with an enhanced tensile out-of-plane strain $\varepsilon_{zz}$ is clearly visible in Fig. 4(b). This is confirmed by inspecting a line profile along $x$ (Fig. 4(c)) obtained by averaging over the $y$ range indicated by horizontal dashed lines in Fig. 4(a) and (b). Both the targeted domain as well as the surrounding matrix imaged by 5D- SXDM show an enhanced tensile strain while the rest of the sample imaged solely by 4D-SXDM was not impacted by the X-ray exposure. Thus, the approximately 11 hours of continuous X-ray illumination required to collect the three 5D-SXDM datasets must have induced a lattice distortion in the congruent $LiNbO_3$ crystal, confined to the illuminated area.

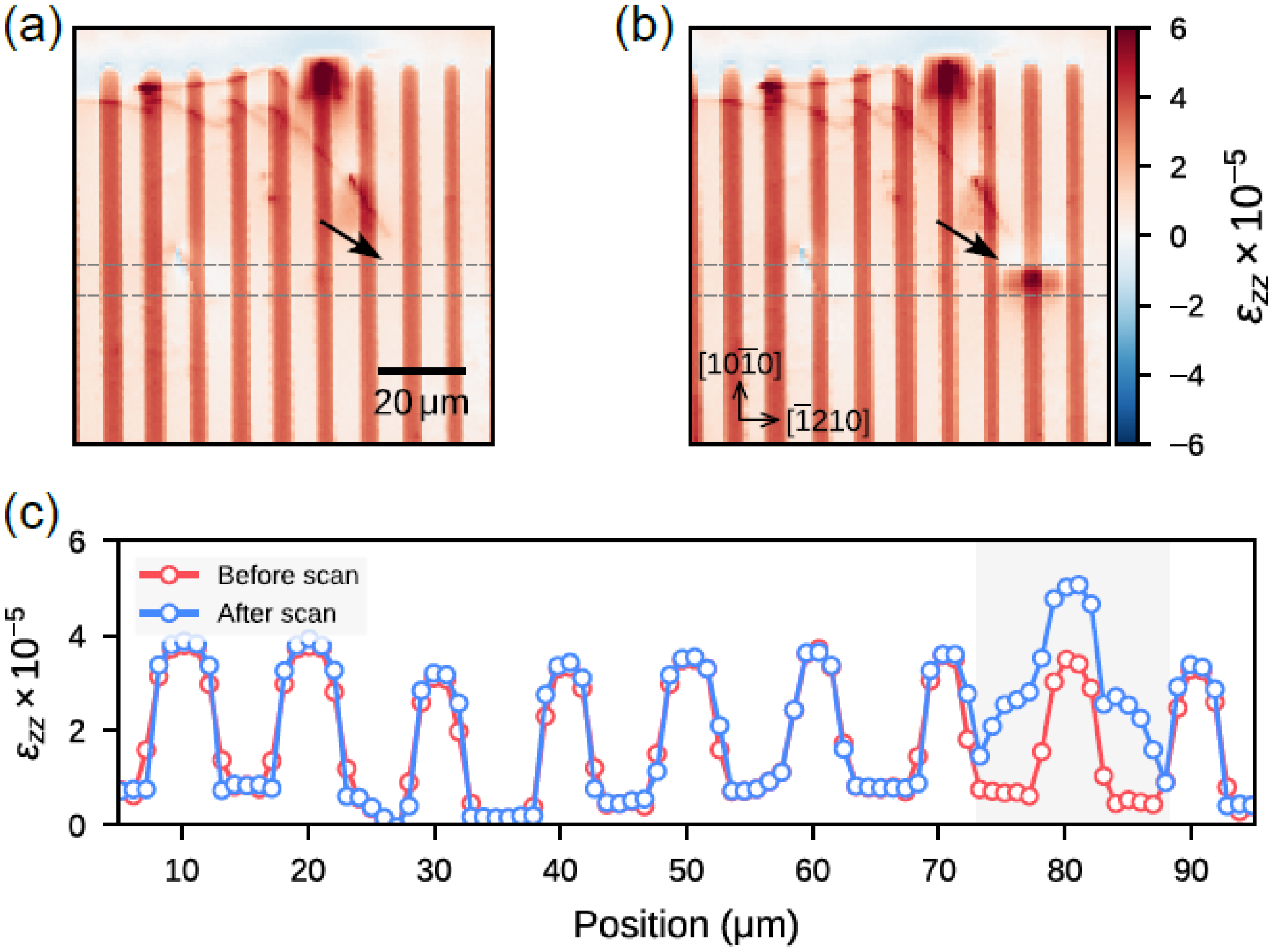

**Fig. 4 : Evidence of the X-ray bulk photovoltaic effect. (a) Map of $\varepsilon_{zz}$ obtained from a 100 x 100 $µm^2$ (3 0 12) 4D-SXDM scan. (b) The same map shown in (a) after the high-resolution (0 0 12) map shown in Fig. 1(e) was taken over the target domain, indicated here and in (a) by a black arrow. (c) Profiles extracted from the data shown in (a) and (b) highlighting the $\varepsilon_{zz}$ induced by prolonged local exposure to 9 keV X-rays.**

The out-of-plane lattice parameter expansion is unlikely due to localized heating since it persists several hours after irradiation and is instead most probably a result of the bulk photovoltaic effect (BPVE). The 9 keV X-ray photons impinging on the congruent $LiNbO_3$ crystal excite electrons from the valence band to the conduction band. The lack of inversion symmetry inherent to the ferroelectric $LiNbO_3$ unit cells leads to the displacement of the photogenerated charge carriers in direct space, inducing an uneven distribution of charge carriers and thus a net photovoltaic DC current. Under open-circuit conditions, this photocurrent leads to the accumulation of charge and the establishment of a static internal electric field resulting in the out-of-plane lattice parameter expansion. While the field does not necessarily develop parallel to $P_s$, its direction is dictated by it, so that the effect between opposite domains is of comparable magnitude.

In conclusion, high-resolution scanning X-ray diffraction microscopy of three non-collinear Bragg reflections using sub-100 nm hard X-ray beams allowed to image all strain tensor and rotation tensor components in a periodically poled congruent $LiNbO_3$ crystal with a spatial resolution of 65 nm evidencing variations of the order of few $10^{-5}$ and few $10^{-5}$ radians, respectively, within a spatial range of as large as 250 nm in the vicinity of the domain walls. Defects and defect clusters segregating at domain walls in congruent $LiNbO_3$ produce an internal electric field of about 3.3 kV/mm which is at the origin of the complex strain state.

Beyond their structural signature, these defect-induced internal fields have important implications for the control of ferroelectric domains. Defects and defect clusters inevitably influence domain wall motion through pinning, while the associated internal electric field acts as an imprint that shifts the hysteresis loop and modifies the positive and negative coercive fields. Consequently, the local defect distribution governs not only domain stability but also the switching behavior and mobility of domain walls. These findings highlight the importance of understanding and controlling defect populations and the resulting internal fields as a route toward tailoring domain configurations, enhancing switching reliability, and engineering the functional response of ferroelectric materials for domain-wall-based devices.

The ongoing upgrades of major synchrotron sources and beamlines worldwide, together with the continued reduction of hard X-ray focal spot sizes, will further improve spatial resolution, ultimately enabling direct imaging of the strain field within as-grown ferroelectric domains and in the vicinity of as-grown domain walls. Such capabilities will provide valuable insight into the interplay between defects, internal fields, and domain wall dynamics, opening new opportunities for the deterministic control of ferroelectric domain structures. It should also be noted that intense nanofocused hard X-ray beams may modify the polarization state of ferroelectric materials through the bulk photovoltaic effect, thereby inducing additional strain in the crystal under investigation.

# Acknowledgement

The authors acknowledge the European Synchrotron Radiation Facility (ESRF) for provision of synchrotron radiation facilities under proposal MA-4441 and on beamline ID01. We thank S. Leake for assistance and support during the beamtime. CD and DJK acknowledge funding by the European Union of the project number *101098216* (ERC Advanced Grant, LUCIOLE,). Views and opinions expressed are, however, those of the authors only and do not necessarily reflect those of the European Union or the European Research Council Executive Agency. Neither the European Union nor the granting authority can be held responsible for them.